\documentclass[aps,prl,twocolumn,superscriptaddress,amsmath,amssymb,floatfix]{revtex4-2}
\usepackage{graphicx}
\usepackage{dcolumn}
\usepackage{bm}
\usepackage{booktabs}
\usepackage{xcolor}
\usepackage{listings}
\usepackage{txfonts}
\usepackage[breaklinks,colorlinks,linkcolor=blue,citecolor=blue,urlcolor=blue]{hyperref}
\usepackage{orcidlink}
\usepackage{float}     
\usepackage{placeins}  
\newcommand{\ii}{\mathrm{i}}
\newcommand{\ee}{\mathrm{e}}
\newcommand{\dd}{\mathrm{d}}
\newcommand{\Real}{\mathrm{Re}\,}

\newcommand{\prlsec}[1]{%
    \par\medskip
    \noindent{\normalfont\bfseries\itshape #1}\hspace{0.9 em}\ignorespaces
}

\begin{document}

\setlength{\dbltextfloatsep}{12pt plus 2pt minus 4pt}
\setlength{\dblfloatsep}{12pt plus 2pt minus 2pt}
\setlength{\textfloatsep}{12pt plus 2pt minus 4pt}
\setlength{\floatsep}{12pt plus 2pt minus 2pt}
\setlength{\intextsep}{12pt plus 2pt minus 4pt}
\renewcommand{\topfraction}{0.9}
\renewcommand{\dbltopfraction}{0.9}
\renewcommand{\textfraction}{0.08}
\renewcommand{\floatpagefraction}{0.85}
\renewcommand{\dblfloatpagefraction}{0.55}

\title{Causal Onset of  Kerr Black Hole Ringdown}
\author{Jingxu Wu\,\orcidlink{0009-0003-5685-8188}}
\email{wuxj@my.msu.ru}
\affiliation{Tsung-Dao Lee Institute, Shanghai Jiao Tong University,
520 Shengrong Road, Shanghai 201210, China}
\affiliation{Faculty of Physics, Lomonosov Moscow State University,
Moscow 119991, Russia}

\author{Zhen Pan\,\orcidlink{0000-0001-9608-009X}}
\email{zhpan@sjtu.edu.cn}
\affiliation{Tsung-Dao Lee Institute, Shanghai Jiao Tong University,
520 Shengrong Road, Shanghai 201210, China}
\affiliation{School of Physics \& Astronomy, Shanghai Jiao-Tong University, 800 Dongchuan Road, Shanghai 200240,  China}

\begin{abstract}
Black hole (BH) spectroscopy models gravitational-wave
ringdown with constant-amplitude quasinormal modes (QNMs),
yet a unified causal convergence criterion for Schwarzschild
and Kerr BHs has been lacking.
For a point particle plunging into a Kerr BH of mass $M$,
we show that a dominant interior fold $u'(r_f)=0$ of the
retarded time along the trajectory fixes a common onset
$U_f=\Real[u(r_f)]$.
Provided the remaining prefactors are subexponential,
the QNM series of every gravitational multipole
converges absolutely for $u>U_f$ and diverges for $u<U_f$.
As the BH spin $a\to0^+$, the equatorial fold
$r_f\simeq(2M)^{1/3}a^{2/3}\to0^+$ continuously recovers the
Schwarzschild onset $U_f=u_S=v_S$ at singularity impact, where $u_S$ and $v_S$ are the retarded and advanced times at which the particle reach the singularity, respectively.
For plunges from inner most stable circular orbits (ISCO), the fold crosses the Cauchy horizon 
at $a/M\simeq0.8903$ and for $a/M > 0.9108$ the onset precedes the light-ring crossing.
In the extremal spin limit $a\to M^-$, the scaled onset
$\kappa_{\rm H} U_f^{\rm ISCO}\to1.0657$, where $\kappa_{\rm H}$ is the surface gravity.
\end{abstract}

\maketitle

\prlsec{Introduction.}
Black hole (BH) ringdown encodes the quasinormal-mode (QNM) spectrum of the
remnant~\cite{ReggeWheeler1957,Zerilli1970,Press1971,Teukolsky1973,ChandrasekharDetweiler1975,Echeverria1989,Dreyer2004,BertiCardosoWill2006,Berti2009},
providing a basis for gravitational-wave tests of the Kerr hypothesis~\cite{Isi2019,IsiFarr2021,Cotesta2022,FinchMoore2022}.
The LIGO–Virgo detections of binary black hole mergers have begun to enable such tests ~\cite{Abbott2016a,Abbott2016b,Abbott2021}.
A fundamental question is \emph{when} the constant-amplitude QNM expansion converges at future null infinity $\mathcal{I}^+$.
Although multi-overtone fits can reproduce waveforms near the strain peak~\cite{Giesler2019}, their interpretation remains complicated
by prompt emission, transient excitation, and nonlinear contributions~\cite{Oshita2021,Baibhav2023,Nee2023,Mitman2023,Cheung2023,TakahashiMotohashi2024}.

Building on the decomposition of the Schwarzschild Green's function into prompt response,
QNM residues, and power-law tail~\cite{Price1972,Leaver1986,SunPrice1988,Andersson1995,Andersson1997,Su:2026fvj,Ma:2026qbq},
Kuntz~\cite{Kuntz2026} established that, for a point particle plunging into a Schwarzschild BH, the constant-amplitude QNM expansion
converges only after the singularity-impact time $u=v_S$. Here $u$ is the retarded time along the trajectory and $v_S$ is the advanced time at which the particle
reaches the central singularity. The dynamical-amplitude expansion, by contrast, reproduces the full waveform 
starting at the earlier time $u > u_B := u(r_B)$, once the particle has crossed the exterior bounce radius  $r_B=2.5569\,M$~\cite{Arnaudo:2026tcy,DeAmicis:2026wqd}. For Kerr BHs, the oblate and prolate
bounce surfaces governing the source-free Green's function were independently identified~\cite{CKB2026,AW2026},
alongside complementary analyses of spin-dependent ringdown transitions~\cite{Oshita2026,Su2026,Kubota2026}.
The convergence boundary for sourced Kerr plunges, however, remains undetermined.

In this Letter, we derive such a causal convergence criterion for Kerr plunges.
We show that the convergence boundary $U_f:=\Real[u(r_f)]$ is set by an interior fold $u'(r_f)=0$ of the plunging geodesic or by the endpoint $r_f=0$.
Its physics is a local balance between amplitude growth and exponential damping.
The source phase $\ee^{\ii\omega t(r)}$ combines with the ingoing radial phase $\ee^{-\ii\omega r_*(r)}$ to yield $\ee^{\ii\omega u(r)}$, where $u(r)=t(r)-r_*(r)$ and $r_*$ is the tortoise coordinate.
At high overtones $\omega=m\Omega_{\rm H}-\ii\gamma$ with $\gamma\to\infty$, steepest descent at the fold yields excitation amplitudes of size $\gamma_n^{p_h}\ee^{\gamma_n U_f}$ [Eq.~\eqref{eq:Almn}], where $p_h=p_h(\ell,m)$ is the multipole-dependent algebraic exponent.
Each term of the constant-amplitude QNM series is damped by $\ee^{-\gamma_n u}$.The series converges absolutely for $u>U_f$ and diverges for $u<U_f$, with convergence at $u=U_f$ determined by the algebraic prefactors and residue phases.
Thus, $U_f$ is the abscissa of convergence of the mode series.The Kerr interior fold continuously recovers the Schwarzschild singularity-impact boundary as $a\to0^+$ and crosses the Cauchy horizon at a critical spin.
We further derive a two-term near-extremal scaling law for the onset.
Time-domain comparisons through $N=150$ at $a=0$ and $a/M=0.7$ support the predicted multipole-independent onset in a common light-ring (LR) frame.
We set $G=c=1$ and use $M=1$ where convenient.

\prlsec{Teukolsky equation and Green's function.} Consider a point mass $\mu\ll M$ plunging along a geodesic $\mathcal{O}=(E,L_z,Q)$~\cite{BPT1972} into a Kerr BH of mass $M$ and spin $0\leq a<M$, where $E$, $L_z$, and $Q$ are the specific energy, axial angular momentum, and Carter constant.
In Boyer--Lindquist coordinates $(t,r,\theta,\phi)$, we set $\Delta(r)=r^2-2Mr+a^2=(r-r_+)(r-r_-)$, with horizons $r_\pm=M\pm\sqrt{M^2-a^2}$, horizon angular velocity $\Omega_{\rm H}=a/(2Mr_+)$ and surface gravity $\kappa_{\rm H} = (r_+-r_-)/(4Mr_+)$.
The tortoise coordinate is
\begin{equation}
r_*(r)=r+\frac{2Mr_+}{r_+-r_-}\ln\frac{|r-r_+|}{2M}
-\frac{2Mr_-}{r_+-r_-}\ln\frac{|r-r_-|}{2M},
\label{eq:rstar}
\end{equation}
which reduces for $a=0$ to $r_*(r)=r+2M\ln|r/(2M)-1|$ with $r_*(0)=0$. Along the worldline, we define the retarded and advanced times $u(r)=t(r)-r_*(r)$ and $v(r)=t(r)+r_*(r)$. For convenience, we introduce symbols $u_S:= u(0)$ and $v_S:=v(0)$.

At future null infinity $\mathcal{I}^+$, the outgoing Weyl scalar $\psi_4$ follows from the retarded Green's function of the spin-$s=-2$ Teukolsky equation~\cite{Teukolsky1973,SasakiTagoshi2003}, written as a causal Bromwich inversion,
\begin{multline}
r\psi_4(u,\theta,\phi)
=\frac{1}{2\pi}\sum_{\ell m}
\int_{-\infty+\ii\varepsilon}^{+\infty+\ii\varepsilon}
\dd\omega\,\ee^{-\ii\omega u}\\
\times {}_{-2}S_{\ell m}(\theta;a\omega)\,
\ee^{\ii m\phi}\frac{I_{\ell m}(\omega)}
{\mathcal{W}_{\ell m}(\omega)},
\label{eq:bromwich}
\end{multline}
where $(\theta,\phi)$ is the observer's direction, $\varepsilon>0$ places the contour above all singularities in the complex $\omega$-plane, and ${}_{-2}S_{\ell m}(\theta;a\omega)$ are spin-weighted spheroidal harmonics ($\ell\geq 2$, $|m|\leq\ell$). The strain at $\mathcal{I}^+$ is $h=-(2/\omega^2)\psi_4$ in frequency space.
The radial Wronskian $\mathcal{W}_{\ell m}(\omega)=2\ii\omega B^{\rm inc}_{\ell m}(\omega)$ is determined by the incident amplitude $B^{\rm inc}_{\ell m}$ at infinity of the horizon-ingoing solution $R^{\rm in}_{\ell m}(r,\omega)$, with the upgoing solution $R^{\rm up}_{\ell m}(r,\omega)$ normalized to unit outgoing amplitude at infinity.
The worldline source integral is
\begin{equation}\label{eq:I}
I_{\ell m}(\omega)=\int\dd r\,R^{\rm in}_{\ell m}(r,\omega)
\mathcal{T}_{\ell m}(r,\omega)\ee^{\ii\Phi_{\ell m}(r;\omega)},
\end{equation}
with projected point-particle source operator $\mathcal{T}_{\ell m}$ and geodesic phase $\Phi_{\ell m}(r;\omega)=\omega t(r)-m\phi(r)$.

\prlsec{Causal onset criterion of BH ringdown.}The constant-amplitude QNM strain series
\begin{equation}\label{eq:qnm}
h_{\ell m}^{\rm QNM}(u)
=\sum_n A_{\ell mn}\,\ee^{-\ii\omega_{\ell mn}u}
\end{equation}
is damped by $\ee^{-\gamma_n u}$, where $\omega_{\ell mn}=\sigma_{\ell mn}-\ii\gamma_n$ ($\gamma_n=-\operatorname{Im}\omega_{\ell mn}>0$) are the QNM frequencies and $A_{\ell mn}$ are the excitation amplitudes.
The series converges for $u>U_{\ell m}$ and diverges for $u<U_{\ell m}$, with convergence boundary
\begin{equation}\label{eq:Ulm}
U_{\ell m}=\limsup_{n\to\infty}
\frac{1}{\gamma_n}
\ln\left|\frac{A_{\ell mn}}{A_{\rm ref}}\right|,
\end{equation}
for any fixed normalization $A_{\rm ref}>0$.

\emph{Theorem.}---For a point mass plunging along a geodesic $\mathcal{O}$ into a Kerr BH, the convergence boundary of Eq.~\eqref{eq:qnm}, when governed by a dominant fold or endpoint of the analytically continued source integral, is
\begin{equation}
U_{\ell m}=U_f(\mathcal{O})
\equiv\operatorname{Re}[u(r_f)],
\label{eq:Uf}
\end{equation}
where $u(r)=t(r)-r_*(r)$ is the analytically continued
retarded time along the plunge. Here $r_f$ denotes either a nondegenerate interior fold satisfying $u'(r_f)=0$ or the dominant endpoint $r_f=0$.

\emph{Proof.}---The QNM frequencies $\omega_{\ell mn}$ are simple zeros of $\mathcal{W}_{\ell m}(\omega)$. Evaluating the residues of Eq.~\eqref{eq:bromwich} and converting to strain via $h=-(2/\omega^2)\psi_4$ yields
\begin{equation}
A_{\ell mn}
=\frac{\mathcal{C}}{\omega_{\ell mn}^{2}} \,
{}_{-2}S_{\ell m}(\theta;a\omega_{\ell mn})\,
\frac{I_{\ell m}(\omega_{\ell mn})}
{\partial_\omega\mathcal{W}_{\ell m}(\omega_{\ell mn})}\ ,
\label{eq:Ares}
\end{equation}
with $\mathcal{C}$ independent of $n$.In the high-overtone limit $\gamma_n\to+\infty$,the exponential growth of $A_{\ell mn}$ is governed by $I_{\ell m}(\omega_{\ell mn})$. On the oblate branch, the ingoing WKB component takes the form $\mathcal{R}_{\rm in}(r,\omega)
\ee^{-\ii\Phi_*(r;\omega)}$~\cite{CKB2026,AW2026}, where $\mathcal{R}_{\rm in}$ is algebraic in $\omega$ and $\Phi_*'=[(r^2+a^2)\omega-am]/\Delta(r)$. By Eq.~\eqref{eq:rstar},
$\Phi_*=\omega r_*(r)-m\chi(r)$, with $\chi'(r)=a/\Delta(r)$. Combining this with $\Phi_{\ell m}=\omega t(r)-m\phi(r)$ yields the phase factor $\ee^{\ii\omega u(r)}$ up to an $\omega$-independent factor$\ee^{-\ii m[\phi(r)-\chi(r)]}$. For bounded $\sigma_{\ell mn}$,
$|\ee^{\ii\omega_{\ell mn}u(r)}| =\ee^{\gamma_n\Real[u(r)]+O(1)}$, so that the leading saddle points satisfy $u'(r)=0$.

At a nondegenerate fold $r_f$, steepest descent gives
\[
I_{\ell m}(\omega_{\ell mn})
\simeq
\left[
\frac{2\pi}{-\ii\omega_{\ell mn}u''(r_f)}
\right]^{1/2}
\mathcal{G}_{\ell m}(\omega_{\ell mn})
\ee^{\ii\omega_{\ell mn}u(r_f)},
\]
where $\mathcal{G}_{\ell m}$ collects the algebraic source and WKB prefactors.

For a dominant endpoint at $r_f=0$, introducing $x=[u(0)-u(r)]/M$ along the steepest-descent contour gives the local contribution
\[
I_{\ell m}^{\rm end}(\omega_n)
\simeq\ee^{\ii\omega_n u(0)}
\int_0^\delta \dd x\,F_{\ell m}(x,\omega_n)
\ee^{-\ii M\omega_n x},
\]
where $F_{\ell m}$ includes the source prefactor and the Jacobian.
For a uniform endpoint expansion $F_{\ell m}\sim C_{\ell m}(\omega_n)x^{\nu-1}$ with $\nu>0$, Watson's lemma yields
\[
I_{\ell m}^{\rm end}(\omega_n)
\sim
\frac{C_{\ell m}(\omega_n)\Gamma(\nu)}
{(\ii M\omega_n)^\nu}
\ee^{\ii\omega_n u(0)}.
\]
Thus the endpoint and interior fold share the same exponential dependence $\ee^{\gamma_n\operatorname{Re}[u(r_f)]}$, with different algebraic prefactors. 
%In Schwarzschild spacetime, $r_*(0)=0$ recovers $U_f=u(0)=v(0)$~\cite{Kuntz2026}.

Provided the remaining factors in Eq.~\eqref{eq:Ares} scale algebraically with $\gamma_n$, the $n$th QNM term therefore satisfies
\begin{equation}
|A_{\ell mn}\ee^{-\ii\omega_{\ell mn}u}|
\sim\mathcal{A}_{\ell m}(M\gamma_n)^{p_h}
\ee^{-\gamma_n(u-U_f)},
\label{eq:Almn}
\end{equation}
where $p_h$ is the corresponding algebraic exponent. Substituting Eq.~\eqref{eq:Almn} into Eq.~\eqref{eq:Ulm} gives
\[
\frac{1}{\gamma_n}
\ln\left|\frac{A_{\ell mn}}{A_{\rm ref}}\right|
=U_f+\frac{p\ln(M\gamma_n)+O(1)}{\gamma_n}
\longrightarrow U_f.
\]
This establishes $U_{\ell m}=U_f(\mathcal{O})$. Since $\gamma_n$ grows linearly with $n$, the series converges absolutely for $u>U_f$ and diverges for $u<U_f$. At equality, absolute convergence requires
$p<-1$. $\square$

\begin{figure*}[htbp]
\centering
\includegraphics[width=1\textwidth]{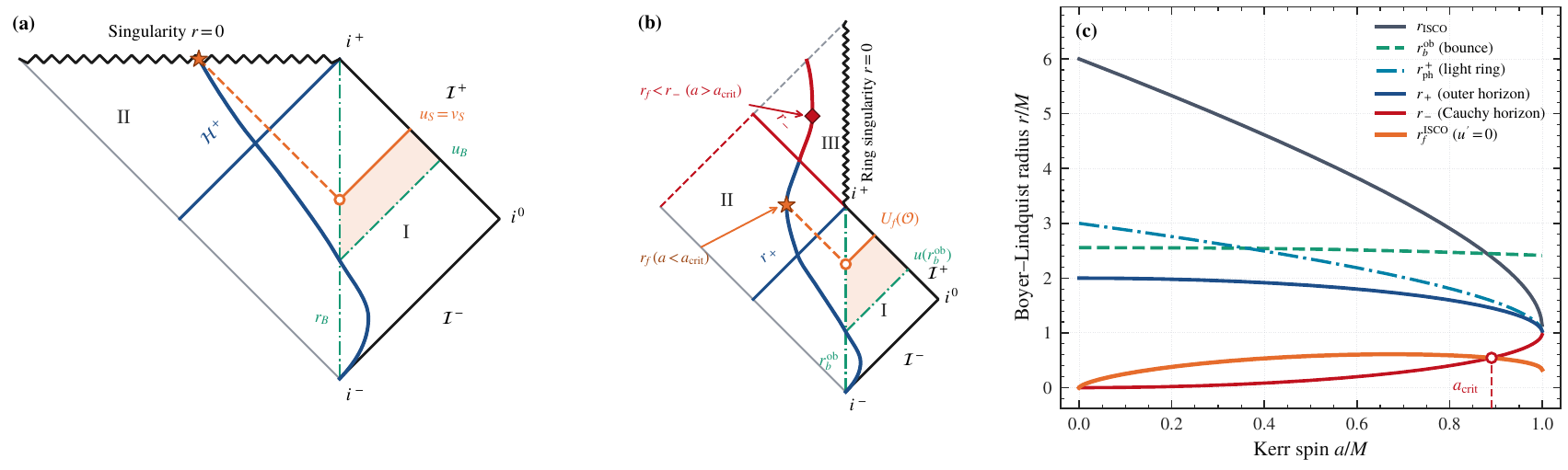}
\caption{Causal geometry and spin dependence of the ringdown onset. (a) Schwarzschild conformal diagram showing the bounce radius $r_B$, the singularity-impact onset $u_S=v_S$~\cite{Kuntz2026}, and the shaded dynamical window $[u_B,u_S]$. (b) Kerr conformal diagram showing the interior fold in Block~$\mathbf{II}$ (star) and Block~$\mathbf{III}$ (diamond), below and above the critical spin,
respectively. (c) Spin dependence of the ISCO, oblate bounce radius, prograde light ring, horizons $r_\pm$, and ISCO fold. The open circle marks the Cauchy-horizon crossing at $a_{\rm crit}^{\rm ISCO}\simeq0.8903M$.}
\label{fig:penrose}
\end{figure*}

\prlsec{Spin-dependent ringdown onset.} Along the plunge,
\begin{equation}
\frac{\dd u}{\dd r}
=-\frac{1}{\sqrt{R_Q(r)}}\!
\left[\frac{(r^2+a^2)\bigl(P(r)+\sqrt{R_Q(r)}\bigr)}{\Delta(r)}
+aB_{\rm eff}(r)\right]\!,
\label{eq:dudr}
\end{equation}
where $P(r)=E(r^2+a^2)-aL_z$, $B=L_z-aE$, $B_{\rm eff}(r)=L_z- aE\sin^2\theta(r)$, and $R_Q(r)=P(r)^2-\Delta(r)(r^2+B^2+Q)$.
Three regimes arise:
\begin{itemize}
    \item \textit{Kerr prograde plunges ($a>0$, $B_{\rm eff}>0$):} The condition $u'(r)=0$ reduces to
    \begin{equation}
    \begin{aligned}
    \mathcal{P}_{6,Q}(r)\equiv{}
    &(r^2+a^2)^2(r^2+B^2+Q)\\
    &+2aB_{\rm eff}(r^2+a^2)P(r)
    +a^2B_{\rm eff}^2\Delta(r)=0.
    \end{aligned}
    \label{eq:sextic}
    \end{equation}
    For equatorial prograde plunges ($Q=0$, $B_{\rm eff}=B>0$), Eq.~\eqref{eq:sextic} has a unique physical interior fold $r_f(\mathcal{O})\in(0,r_+)$ with $u''(r_f)>0$; when this fold dominates the source integral, $U_f(\mathcal{O})=\operatorname{Re}[u(r_f)]$.

    \item \textit{Schwarzschild plunges:} No finite fold exists. The dominant saddle runs to the end point $r=0$ where $r_*(0)=0$, giving $U_f(\mathcal{O})=u_S=v_S$~\cite{Kuntz2026}.

    \item \textit{Kerr plunges with $B_{\rm eff}\leq 0$:}No regular real interior fold exists on the physical branch; when $r=0$ dominates the source integral, $U_f(\mathcal{O})=\operatorname{Re}[u(0)]=\operatorname{Re}[v(0)-2r_*(0)]$.
\end{itemize}

Fig.~\ref{fig:penrose} illustrates the geometric origin of $U_f$ across spin: the central singularity for Schwarzschild (panel a) versus the interior fold $u'(r_f)=0$ for equatorial prograde Kerr plunges (panel b). Panel (c) compares several characteristic radii of Kerr spacetime, including inner most stable circular orbit (ISCO, $r_{\rm ISCO}$),  prograde light ring $r_{\rm ph}^+$,
oblate bounce radius $r_{\rm b}^{\rm ob}$,  horizons $r_{\pm}$, and ISCO fold $r_f^{\rm ISCO}$. 

Integrating Eq.~\eqref{eq:dudr} from $r_{\rm ph}^+$ to $r_f$ along the analytically continued plunge and taking the real part yields the LR-referenced onset $U_f^{\rm ISCO}-u_{\rm LR}$ (see Fig.~\ref{fig:S_fullspin} in the Supplemental Material). It decreases from $8.613\,M$ at $a=0$ to $4.296\,M$ at $a/M=0.7$, changes sign near $a/M\simeq0.9108$, and reaches $-17.257\,M$ at $a/M=0.99$.
Thus, at sufficiently high spin, the constant-amplitude QNM series begins to converge before the LR crossing.

To isolate the near-horizon extremal Kerr (NHEK)
scaling~\cite{BardeenHorowitz1999}, we choose a reference
point at a fixed scaled position along the plunge,
$r_{\rm ref}=2r_+r_{\rm ISCO}/(r_{\rm ISCO}+r_+)$.
% We define the onset relative to the Boyer--Lindquist
% time at $r_{\rm ref}$ as
% $\widehat U_f^{\rm ISCO}\equiv
% U_f^{\rm ISCO}-t(r_{\rm ref})$,
% so that
% $U_f^{\rm ISCO}-u(r_{\rm ref})
% =\widehat U_f^{\rm ISCO}+r_*(r_{\rm ref})$.
In the near-extremal limit
$\epsilon=\sqrt{1-a^2/M^2}\to0^+$,
$r_{\rm ref}-M\simeq2^{-2/3}M\epsilon^{2/3}$ and
$r_*(r_{\rm ref})\simeq-2^{5/3}M\epsilon^{-2/3}$,
whereas Eq.~\eqref{eq:sextic} gives
$r_f^{\rm ISCO}/M=x_0+O(\epsilon^{2/3})$,
where $x_0\simeq0.2941$ is the unique positive root
of $x^5+3x^3+2x-2/3=0$.
Thus, the fold remains well inside the Cauchy horizon
as $a\to M^-$.
Integration of Eq.~\eqref{eq:dudr} yields
\begin{equation}
\begin{aligned}
\frac{U_f^{\rm ISCO}-u(r_{\rm ref})}{M}
={}&\frac{4\sqrt{2}-4\ln(1+\sqrt{2})}{\epsilon}\\
&+\frac{4\cdot2^{1/6}-2^{5/3}}{\epsilon^{2/3}}
+O(\epsilon^{-1/3}).
\end{aligned}
\label{eq:nhek_law}
\end{equation}
Since $\kappa_{\rm H}=\epsilon/[2M(1+\epsilon)]$, Eq.~\eqref{eq:nhek_law} gives $\kappa_{\rm H}[U_f^{\rm ISCO}-u(r_{\rm ref})]\to2\sqrt{2}-2\ln(1+\sqrt{2})$. With the time origin fixed at $t(r_{\rm ref})=0$,  $\kappa_{\rm H}u(r_{\rm ref})=O(\epsilon^{1/3})\to0$, so the same limit holds for $U_f^{\rm ISCO}$,
\begin{equation}
\begin{aligned}
\mathcal{U}_{\rm NHEK}^{\rm ISCO}
&=\lim_{a\to M^-}\kappa_{\rm H}
U_f^{\rm ISCO} \\
&=2\sqrt{2}-2\ln(1+\sqrt{2})
\simeq1.0657.
\end{aligned}
\label{eq:nhek_const}
\end{equation}

% Since $\kappa_{\rm H}=\epsilon/[2M(1+\epsilon)]$,
% $\kappa_{\rm H}r_*(r_{\rm ref})
% =O(\epsilon^{1/3})\to0$, one obtains the 
% scaled onset
% \begin{equation}
% \begin{aligned}
% \mathcal{U}_{\rm NHEK}^{\rm ISCO}
% % &\equiv\lim_{a\to M^-}
% % \kappa_{\rm H}\widehat U_f^{\rm ISCO}\\
% &=\lim_{a\to M^-}\kappa_{\rm H}
% U_f^{\rm ISCO} \\
% &=2\sqrt{2}-2\ln(1+\sqrt{2})
% \simeq1.0657.
% \end{aligned}
% \label{eq:nhek_const}
% \end{equation}

The onset remains finite for every $a<M$.
Its $\kappa_{\rm H}^{-1}$ divergence as $a\to M^-$
reflects the slow radial infall and enhanced
gravitational redshift in the near-extremal Kerr throat.
Near $r_{\rm ref}$,
$|\dd r/\dd\tau|=O(\epsilon)$ and
$\dd t/\dd\tau=O(\epsilon^{-2/3})$,
where $\tau$ is the proper time
~\cite{MummeryBalbus2022,Hadar2014}.
Across a radial interval of $O(M\epsilon^{2/3})$,
these scalings yield a coordinate-time interval
$O(M \epsilon^{-1})=O(\kappa_{\rm H}^{-1})$.
The limiting coefficient in Eq.~\eqref{eq:nhek_const}
depends on the chosen throat normalization but is
invariant under bounded shifts of the reference time.
The exactly extremal case requires a separate analysis
owing to the accumulation of zero-damping modes at
the superradiant bound~\cite{CasalsLongoMicchi2019}.

\begin{figure*}[htbp]
\centering
\includegraphics[width=0.92\textwidth]{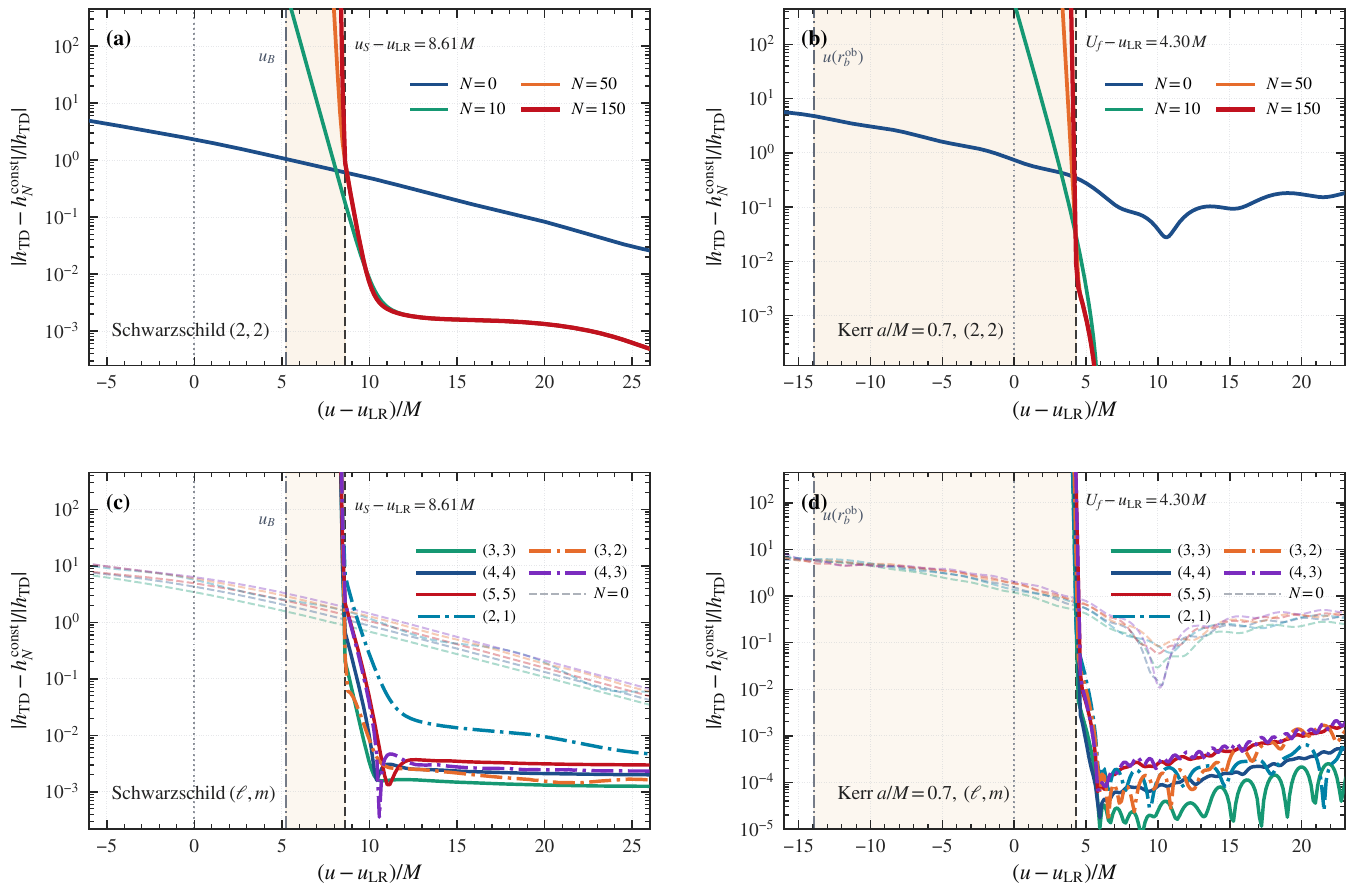}
\caption{Convergence of the constant-amplitude QNM expansion for Schwarzschild and Kerr ISCO plunges in the common light-ring frame $(u-u_{\rm LR})/M$. Panel (a, b): Relative reconstruction errors $|h_{\rm TD}-h_N^{\rm const}|/|h_{\rm TD}|$ for the $(2,2)$ mode with $N=0,10,50,150$. Panel (c, d): Relative errors for six higher multipoles
at $N=150$, with $N=0$ baselines (faint dashed). Vertical dashed lines mark the predicted convergence boundaries, and shaded regions indicate the dynamical-amplitude windows.}
\label{fig:sch_kerr22}
\end{figure*}

\prlsec{Numerical verification.}
We compute time-domain ISCO-plunge waveforms $h_{\rm TD}(u)$ at $\mathcal{I}^+$ via Regge--Wheeler--Zerilli evolution~\cite{ReggeWheeler1957,Zerilli1970} (Schwarzschild) and Teukolsky inversion~\cite{Teukolsky1973,SasakiTagoshi2003} (Kerr), and compare them with the truncated constant-amplitude QNM sum
\begin{equation}
h_{\ell m,N}^{\rm const}(u)
=\sum_{n=0}^{N}A_{\ell mn}\,\ee^{-\ii\omega_{\ell mn}u},
\label{eq:hconst}
\end{equation}
using Leaver--Nollert frequencies $\omega_{\ell mn}$~\cite{Leaver1985,Nollert1993} and excitation amplitudes $A_{\ell mn}$ from Eq.~\eqref{eq:Ares}.

Fig.~\ref{fig:sch_kerr22} shows the relative error $|h_{\rm TD}-h_N^{\rm const}|/|h_{\rm TD}|$ as a function of $u-u_{\rm LR}$.
For the $(2,2)$ mode, increasing $N$ sharpens the transition at $(U_f-u_{\rm LR})/M\simeq8.613$ for Schwarzschild and $4.296$ for Kerr $a/M=0.7$, amplifying the error before $U_f$ and suppressing it afterward. The six higher multipoles exhibit the same transition
within numerical resolution as shown in Fig.~\ref{fig:sch_kerr22} (c) and (d).
For Kerr, we benchmark the reconstruction through $N=12$ using 35-digit Leaver--Nollert calculations (Fig.~\ref{fig:S_mode32_N12}) and extend it to
$N=150$ using the asymptotic model below. 

While the fold fixes the exponential growth rate in Eq.~\eqref{eq:Almn}, the algebraic exponent depends on the angular projection and radial QNM residue (see Supplemental Material),
\begin{equation}
\begin{aligned}
p_h(\ell,m)&=\alpha_{\ell m}+\nu_{\ell m}-\frac12,\\
p_{\psi_4}(\ell,m)&=p_h(\ell,m)+2,
\end{aligned}
\label{eq:ph_hierarchy}
\end{equation}
where $\alpha_{\ell m}$ and $\nu_{\ell m}$ denote their respective algebraic exponents, and $-1/2$ arises from the Gaussian saddle. For the $N=150$ reconstruction, we adopt $p_h^{\rm model}=2[\ell-\max(|m|,2)]+|m-2|-1/2$, giving $p_{\psi_4}^{\rm model}(3,2)=7/2$,close to the fitted oblate Green's-function exponent $p_{\rm ob}=3.4999$ of Ref.~\cite{CKB2026}. These algebraic factors govern absolute convergence at $u=U_f$ without shifting the onset.

\prlsec{Discussion.}
Two physical points merit emphasis. First, for $a>a_{\rm crit}^{\rm ISCO}$, having $r_f<r_-$ does \emph{not} imply causal propagation from inside the Cauchy horizon to $\mathcal{I}^+$, nor is it invalidated by classical mass inflation at $r_-$~\cite{PoissonIsrael1990}. Just as $u_S=v(0)$ in Schwarzschild reflects analytic continuation of the linear retarded Green's function to $r=0$, $U_f$ locates the complex-plane steepest-descent saddle governing convergence of the exterior linear QNM expansion.

Second, $U_f(\mathcal{O})$ is trajectory-dependent (e.g., radial infall at $a=0$ gives $u_S-u_B=0.8675\,M$ versus $3.3722\,M$ for the ISCO plunge; Table~\ref{tab:S1_sch}), and our derivation is exact in the linear extreme-mass-ratio (EMRI) limit. In comparable-mass mergers, nonlinear mode couplings ~\cite{Mitman2023,Cheung2023,Ma2024,Khera2025,Khera:2026kq,Khera:2026cq,Su:2026nlr}  and dynamical background
evolution add further early-time transients; our criterion thus provides both an exact EMRI benchmark and a first-principles causal lower bound on constant-amplitude ringdown convergence.

For GW observations of binary black hole mergers, these results replace ad-hoc start-time rules with a spin- and trajectory-dependent criterion: fitting constant-amplitude QNM overtones at $u<U_f$ probes the divergent regime, requiring either dynamical amplitudes or start times $u>U_f$. Because $U_f$ is independent of $(\ell,m)$ for a given plunge, all multipoles share a common convergence boundary, establishing a unified framework for multi-mode BH spectroscopy and tests of general relativity.

\emph{Acknowledgments.}--- Z.P. is supported by the National
Natural Science Foundation of China (Grant 12673052).

\bibliography{references}
\clearpage

\onecolumngrid
\section*{Supplemental Material}
\twocolumngrid

\appendix

\setcounter{figure}{0}
\renewcommand{\thefigure}{S\arabic{figure}}
\setcounter{table}{0}
\renewcommand{\thetable}{S\arabic{table}}

\section{Closed-Form ISCO Integral, NHEK Expansion, and Schwarzschild Limit}

Here we derive the closed-form ISCO onset integral $U_f^{\rm ISCO}$ and the near-extremal scaling laws reported in Eqs.~\eqref{eq:nhek_law} and~\eqref{eq:nhek_const} of the Main Text.

For equatorial prograde ISCO plunges, the radial potential factorizes as
$R_0(r)=(1-E^2)r(r_i-r)^3$, where
$r_i=r_{\rm ISCO}(a)$~\cite{MummeryBalbus2022}.
Setting $y=\sqrt{r/(r_i-r)}$ gives
$\dd r/\sqrt{R_0}=\Lambda\,\dd y$, with
$\Lambda=2/[r_i\sqrt{1-E^2}]$.
Writing $d=r_+-r_-$ and $P_\pm=P(r_\pm)$, the partial-fraction decomposition yields
\[
\begin{aligned}
\frac{(r^2+a^2)P}{\Delta}+aB
={}&E(r^2+2Mr+4M^2)\\
&+\frac{2M}{d}\left(
\frac{r_+P_+}{r-r_+}
-\frac{r_-P_-}{r-r_-}\right).
\end{aligned}
\]
Since $P_\pm=\pm\sqrt{R_0(r_\pm)}$ for $0<a<M$, the inner-horizon logarithms cancel identically in $u(r)=t(r)-r_*(r)$, while the outer-horizon logarithms add.

\begin{figure}[!t]
\centering
\includegraphics[width=0.48\textwidth]{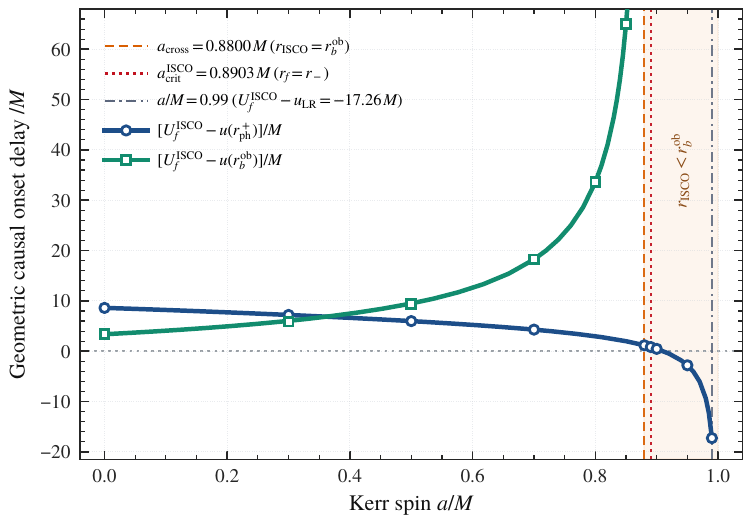}
\caption{Spin dependence of the ISCO ringdown onset
relative to the prograde light-ring crossing (blue)
and the oblate bounce-radius crossing
(green)~\cite{CKB2026,AW2026}.
The shaded region begins at $a/M\simeq0.8800$,
where $r_{\rm ISCO}=r_b^{\rm ob}$.
At higher spins, the ISCO plunge starts inside
the oblate bounce radius.
The fold crosses the Cauchy horizon at
$a/M\simeq0.8903$.
The light-ring-referenced onset changes sign near
$a/M\simeq0.9108$ and reaches $-17.257M$
at $a/M=0.99$.}
\label{fig:S_fullspin}
\end{figure}

Introducing $b_\pm=y(r_\pm)$, we define
\[
\begin{aligned}
J(y)={}&(r_i^2+2Mr_i+4M^2)y\\
&-\left(\frac32r_i^2+2Mr_i\right)\arctan y
+\frac{r_i^2y}{2(1+y^2)},\\
G(y,b)={}&\frac{2by}{1+b^2}
-\ln\frac{(y+b)^2}{(1+y^2)(1+b^2)},\\
\mathcal{F}(r)={}&r+\Lambda E J(y)
+\sum_{\sigma=\pm}
\frac{2Mr_\sigma}{d}G(y,b_\sigma).
\end{aligned}
\]
For $r_+<r_{\rm ref}<r_i$, integration of Eq.~\eqref{eq:dudr} along the analytically continued plunge gives
\begin{equation}
\begin{aligned}
U_f^{\rm ISCO}-u(r_{\rm ref})
={}&\mathcal{F}(r_{\rm ref})-\mathcal{F}(r_f)\\
&-\frac{1}{\kappa_{\rm H}}
\ln\frac{r_+-r_f}{r_{\rm ref}-r_+}\ .
\end{aligned}
\label{eq:S_closed}
\end{equation}
Eq.~\eqref{eq:S_closed} remains regular at $r_f=r_-$ and applies to folds in both Blocks~$\mathbf{II}$ and $\mathbf{III}$.
Fig.~\ref{fig:S_fullspin} shows the Kerr ringdown onset $U_f^{\rm ISCO}-u(r_{\rm ref})$ across Kerr spin $a$ with $r_{\rm ref} = r_{\rm ph}^+$ and $r_b^{\rm ob}$, respectively.

In the near-extremal limit $\epsilon=\sqrt{1-a^2/M^2}\to0^+$,
we set $y_{\rm ref}=\sqrt{2}\,b_+$ and $\alpha=2^{1/3}$.
Using $r_i/M=1+\alpha\epsilon^{2/3}+O(\epsilon^{4/3})$ and $E^2=1-2M/(3r_i)$, we obtain
\[
b_\pm=\frac{\epsilon^{-1/3}}{\sqrt{\alpha}}
\left[1\pm\frac{\epsilon^{1/3}}{2\alpha}
+O(\epsilon^{2/3})\right].
\]
Expanding Eq.~\eqref{eq:S_closed} yields
\[
\begin{aligned}
\frac{U_f^{\rm ISCO}-u(r_{\rm ref})}{M}
={}&\frac{4\sqrt{2}-4\ln(1+\sqrt{2})}{\epsilon}\\
&+\frac{4\cdot2^{1/6}-2^{5/3}}{\epsilon^{2/3}}
+O(\epsilon^{-1/3}).
\end{aligned}
\]
Using $u_{\rm ref}=t(r_{\rm ref})-r_*(r_{\rm ref})$
and Eq.~\eqref{eq:rstar}, we obtain
\[
\frac{r_*(r_{\rm ref})}{M}
=-\frac{2^{5/3}}{\epsilon^{2/3}}
+O(\epsilon^{-1/3}).
\]
This contribution modifies the subleading coefficient of $(U_f^{\rm ISCO}-u_{\rm ref})/M$ to $4\cdot2^{1/6}-2^{5/3}$, recovering
Eq.~\eqref{eq:nhek_law}.Since $\kappa_{\rm H}r_*(r_{\rm ref}) =O(\epsilon^{1/3})\to0$, the scaled onset in Eq.~\eqref{eq:nhek_const} remains unchanged.

In the opposite limit $a\to0^+$, Eq.~\eqref{eq:sextic} reduces, for the nonzero equatorial root, to
\[
r_f(r_f^2+a^2)(r_f^2+a^2+B^2+2aEB)
=2Ma^2B^2.
\]
Since $B\to2\sqrt{3}M$, the leading balance gives $r_f\sim(2M)^{1/3}a^{2/3}$, continuously recovering the Schwarzschild onset $U_f^{\rm ISCO}\to u_S$. Table~\ref{tab:S1_sch} summarizes this limit together with the Schwarzschild radial-infall benchmark~\cite{Kuntz2026}.

\begin{table*}[!t]
\caption{
Schwarzschild limit of the ISCO fold radius
and onset delays.
Here $u_0=u(r_0)$, where $r_0>r_+$ satisfies
$r_*(r_0)=0$ under the normalization of
Eq.~\eqref{eq:rstar}.
For Kerr BHs, $r_0$ generally differs from the
oblate bounce radius $r_b^{\rm ob}$ defined by
$r_*(r_b^{\rm ob})=\Real[r_*(\ii a)]$
~\cite{CKB2026,AW2026}.
As $a\to0^+$, both radii approach the Schwarzschild
bounce radius $r_B\simeq2.5569M$, and $u_0\to u_B$.
The radius ratio at $a=0$ denotes its ISCO limiting
value.
The last row corresponds to radial infall from
rest at infinity.
}
\label{tab:S1_sch}
\centering
\small
\renewcommand{\arraystretch}{1.12}
\setlength{\tabcolsep}{3pt}
\begin{tabular*}{\textwidth}
{@{\extracolsep{\fill}}cccccc@{}}
\hline\hline
$a/M$ & $r_-/M$ & $r_f/M$
& $r_f/(2Ma^2)^{1/3}$
& $(U_f-u_0)/M$
& $(U_f-u_{\rm LR})/M$ \\
\hline
$0.3000$ & 0.046061 & 0.469992 & 0.83240
& 5.805237 & 7.209436 \\
$0.1000$ & 0.005013 & 0.253331 & 0.93328
& 4.041257 & 8.201059 \\
$0.0100$ & 0.000050 & 0.057797 & 0.98832
& 3.437295 & 8.576833 \\
$0.0010$ & $5.0000\times10^{-7}$ & 0.012570
& 0.99771 & 3.378852 & 8.609967 \\
$0.0001$ & $5.0000\times10^{-9}$ & 0.002713
& 0.99953 & 3.372911 & 8.613125 \\
$0$ (ISCO) & 0 & 0 & 1
& 3.372244 & 8.613469 \\
$0$ (radial) & 0 & 0 & ---
& 0.867451 & 4.377312 \\
\hline\hline
\end{tabular*}
\end{table*}
\section{North-Oblate Angular Matching and
Multipole Exponent Hierarchy}

Here we derive the equatorial angular factor entering
Eq.~\eqref{eq:Ares} and the corresponding multipole
exponents in Eq.~\eqref{eq:ph_hierarchy}
of the Main Text.

Setting $x=\cos\theta$, $p=1-x^2$, and $c=a\omega$,
the angular Teukolsky equation for $s=-2$
reads~\cite{Teukolsky1973}
\[
(pS')'
+\left[c^2x^2+4cx-2+A
-\frac{(m-2x)^2}{p}\right]S=0.
\]
For complex $c$, we adopt the bilinear normalization
$\int_{-1}^{1}S^2\,\dd x=1$~\cite{CKB2026}.
Let $y_s$ and $y_n$ denote solutions regular at the
south and north poles, respectively, and define
\[
F(c,A)=(1-x^2)(y_s y_n'-y_s'y_n).
\]
The angular eigenvalues $A_{\ell m}(c)$ are determined
by $F(c,A_{\ell m})=0$.
Differentiating the angular equation with respect to
$A$ and integrating Lagrange's identity over $[-1,1]$
gives, at a simple eigenvalue,
\[
\partial_A F=\int_{-1}^{1}y_s y_n\,\dd x,
\qquad
S(0)^2=\frac{y_s(0)y_n(0)}{\partial_A F}.
\]

Along the north-oblate branch,
$\operatorname{Im}c\to-\infty$, we write
$A_{\ell m}(c)=-c^2+A_1^{(\ell,m)}c+O(1)$
and $k_+=|m-2|/2$.
Introducing the inner variable $\xi=2c(1-x)$
and setting
$y_n=\xi^{k_+}\ee^{-\xi/2}w(\xi)$
reduces the leading-order angular equation to
\[
\xi w''+(1+2k_+-\xi)w'+qw=0,
\]
where $q=A_1^{(\ell,m)}/4-k_++1/2$.
For a nonnegative integer $q$, the corresponding
Laguerre solution is
\[
y_{\rm in}
=\xi^{k_+}\ee^{-\xi/2}
L_q^{(2k_+)}(\xi),
\]
with $A_1^{(\ell,m)}=2(2q+2k_+-1)$.

Away from the poles, writing $\beta=q+k_+$,
the leading WKB transport equation yields
\[
y_{\rm out}
=C_{\rm out}\ee^{-c(1-x)}
(1-x)^\beta(1+x)^{1-\beta}.
\]
Matching the inner and outer solutions in the overlap
region $|c|^{-1}\ll1-x\ll1$ gives
\[
C_{\rm out}\sim
\frac{(-1)^q2^{\beta-1}(2c)^\beta}{q!}.
\]
Defining the bilinear norm
$\mathcal{B}_n=\int_{-1}^{1}y_n^2\,\dd x$
and the normalization factor
\[
\mathcal{N}_{\ell m}(c)
=\frac{\Gamma(q+2k_++1)}
{2c\,q!\,\mathcal{B}_n},
\]
we obtain the equatorial asymptotics
\begin{equation}
\begin{aligned}
{}_{-2}S_{\ell m}(\pi/2;c)^2
&\sim\mathcal{K}_{\ell m}
c^{2\beta+1}\ee^{-2c}
\mathcal{N}_{\ell m}(c),\\
\mathcal{K}_{\ell m}
&=\frac{2^{4\beta-1}}
{q!\,\Gamma(q+2k_++1)}.
\end{aligned}
\label{eq:S_ang}
\end{equation}

For bounded $\Real c$, the exponential factor in
Eq.~\eqref{eq:S_ang} contributes no additional
power of $M\gamma_n$.
Provided $|\mathcal{N}_{\ell m}|$ remains bounded
above and away from zero, the angular contribution
scales as $(M\gamma_n)^{2q+2k_++1}$.

For a nondegenerate radial fold, the Gaussian
integration contributes $(M\gamma_n)^{-1/2}$.
Combining this with the assumed high-frequency
scalings of the inverse Wronskian derivative
$(M\gamma_n)^{-1}$, the point-particle source
$(M\gamma_n)^2$, and the strain conversion
$(M\gamma_n)^{-2}$ in Eq.~\eqref{eq:Ares} gives
\[
\begin{aligned}
p_h(\ell,m)
&=2q+|m-2|-\frac12,\\
p_{\psi_4}(\ell,m)
&=p_h(\ell,m)+2.
\end{aligned}
\]
For branches with $q=\ell-\max(|m|,2)$, this
reproduces Eq.~\eqref{eq:ph_hierarchy}.
\section{Numerical Verification and Multipole Dependence}

\begin{figure*}
\centering
\includegraphics[width=0.85\textwidth]{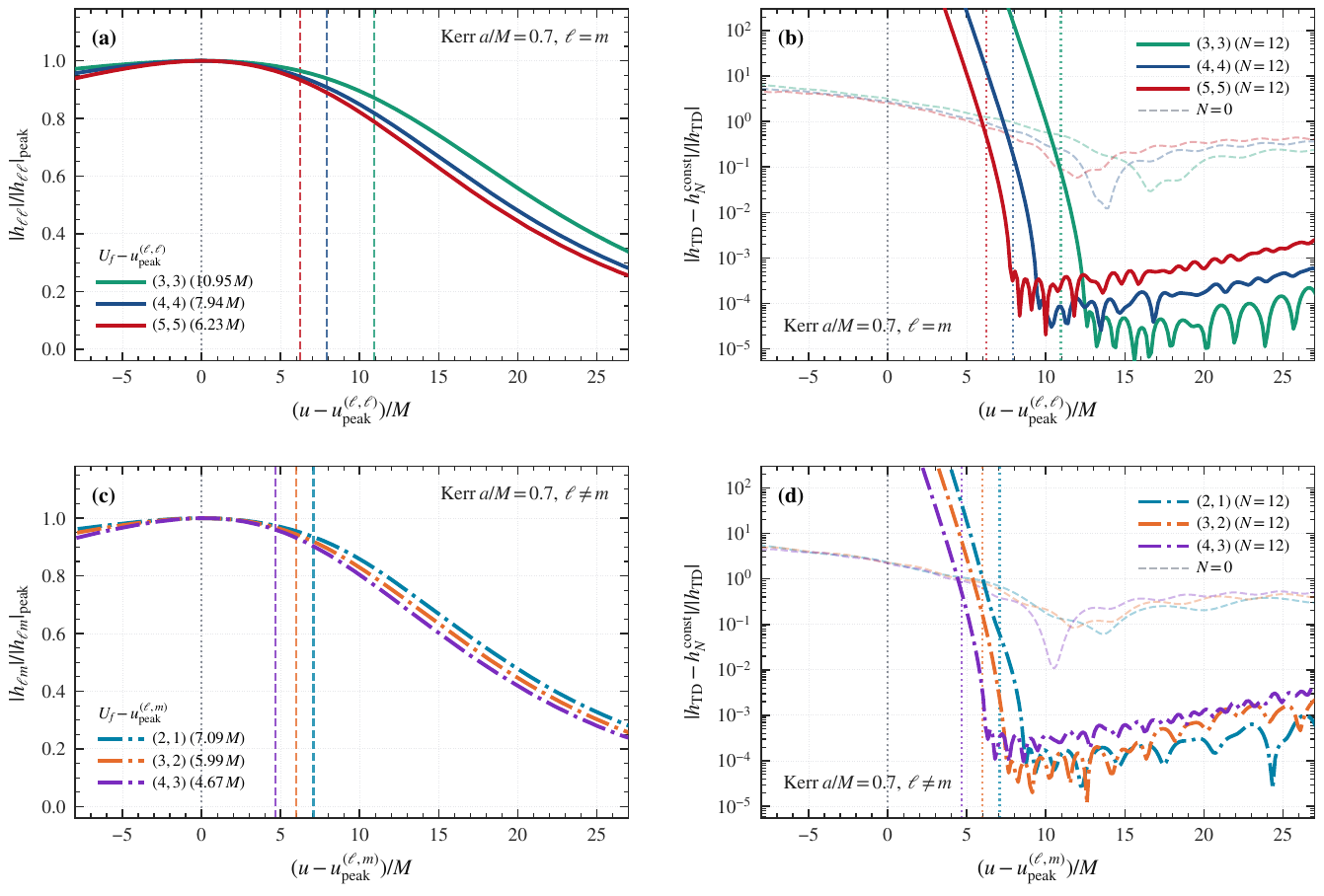}
\caption{Constant-amplitude QNM reconstruction for
a Kerr ISCO plunge at $a/M=0.7$ using
Leaver--Nollert frequencies computed with
35-digit arithmetic.
Panels (a) and (c) show normalized strain envelopes
relative to the individual strain peaks for
$\ell=m$ and $\ell\ne m$, respectively.
Panels (b) and (d) show the corresponding relative
errors $|h_{\rm TD}-h_N^{\rm const}|/|h_{\rm TD}|$
for $N=12$ (solid) and $N=0$ (faint dashed).
Colored vertical lines mark the predicted onset
$U_f-u_{\rm peak}^{(\ell,m)}$ for each multipole.}
\label{fig:S_mode32_N12}
\end{figure*}

Here we describe the numerical reconstructions in Fig.~\ref{fig:sch_kerr22} of the Main Text and relate the common geometric onset to the multipole-dependent strain peaks.
For each multipole $(\ell,m)$, let $u_{\rm peak}^{(\ell,m)}$ denote the retarded time at which the strain amplitude reaches its maximum. 
We define %the peak offset and 
the peak-referenced onset delay as
\begin{equation}
    t_S^{(\ell,m)}=U_f^{\rm ISCO}-u_{\rm peak}^{(\ell,m)}.
\end{equation}

% In Schwarzschild spacetime, modes with the same $\ell$ are isospectral but reach their strain peaks at different times.
% In particular, $t_S^{(2,1)}=-2.463M$ and $t_S^{(4,3)}=-0.209M$,
% indicating that the corresponding QNM expansions begin to converge before their respective peaks. At $a/M=0.7$, all seven multipoles have positive peak-referenced delays, with
% $t_S^{(2,2)}=17.892M$ (Fig.~\ref{fig:sch_kerr22}).
% At $a/M=0.99$, the strain envelopes decrease from their asymptotic ISCO plateaus without a finite plunge peak. The light-ring-referenced onset remains well defined, with $U_f^{\rm ISCO}-u_{\rm LR}=-17.257M$.

For Schwarzschild ISCO plunges, we obtain $h_{\rm TD}$ at $\mathcal{I}^+$ through Regge--Wheeler--Zerilli evolution~\cite{ReggeWheeler1957,Zerilli1970}. The $N=150$ reconstruction in
Fig.~\ref{fig:sch_kerr22} uses Cauchy-regularized excitation amplitudes evaluated by a fast Fourier transform. An independent Teukolsky inversion gives 
$ t_S^{(2,2)} = 9.407M$, compared with $9.423M$ from the time-domain evolution, with peak amplitudes agreeing within $0.6\%$. 
In Schwarzschild spacetime, modes with the same $\ell$ are isospectral but reach their strain peaks at different times.
In particular, $t_S^{(2,1)}=-2.463M$ and $t_S^{(4,3)}=-0.209M$,
indicating that the corresponding QNM expansions begin to converge before their respective peaks.

For Kerr $a/M=0.7$, we compute the QNM frequencies using Leaver--Nollert continued fractions ~\cite{Leaver1985,Nollert1993}. Fig.~\ref{fig:S_mode32_N12} shows the direct reconstruction through $N=12$ using 35-digit arithmetic for the six higher multipoles. The post-onset relative errors reach $3.6\times10^{-5}$--$3.9\times10^{-4}$. For the $N=150$ reconstruction in Fig.~\ref{fig:sch_kerr22}, we combine the numerical QNM spectrum through $j=150$ with the high-overtone amplitude scaling of Eqs.~\eqref{eq:Almn} and~\eqref{eq:ph_hierarchy}. The high-overtone contribution therefore incorporates the predicted convergence boundary.
At $a/M=0.7$, all seven multipoles have positive peak-referenced delays, with
$t_S^{(2,2)}=17.892M$.

\end{document}